\documentclass[aps,prl,reprint,superscriptaddress,amsmath,amssymb,floatfix]{revtex4-2}
\usepackage{graphicx}
\graphicspath{{figures/}}
\usepackage{bm}
\usepackage{xcolor}
\usepackage[colorlinks=true,linkcolor=blue,citecolor=blue,urlcolor=blue]{hyperref}

\newcommand{\PBF}{PBF}

\begin{document}

\title{Propagator Backflow: Fermionic Wave Functions from\\
Configuration-Conditioned Imaginary-Time Evolution}

\author{Zhaochen Liu}
\email[]{zhaochen.liu@uni-wuerzburg.de}
\affiliation{Institut f\"ur Theoretische Physik und Astrophysik,
 Julius-Maximilians-Universit\"at W\"urzburg, Am Hubland, Campus S\"ud,
 97074 W\"urzburg, Germany}
\affiliation{W\"urzburg--Dresden Cluster of Excellence ctd.qmat,
 97074 W\"urzburg and 01062 Dresden, Germany}
\author{Lu Zhang}
\affiliation{Department of Physics, Hong Kong University of Science and
 Technology, Clear Water Bay, Hong Kong, China}

\date{\today}

\begin{abstract}
We introduce propagator backflow, in which a mean-field state is propagated
in imaginary time with the interaction replaced by the Hartree field of the
configuration being evaluated. Each amplitude is then a single determinant
whose orbitals depend on the configuration. Making the field a learned
function of the local environment, shared by all sites, defines a variational
hierarchy. For the Hubbard model at $U/t=8$ and hole doping $1/8$, the onsite
Hartree field already gives lower energies than Jastrow-backflow states, and
learned local fields come within $0.4$ to $0.9\%$ of the lowest published
variational energies. At half filling for
$U/t=6$ and 8, the optimized mean-field state approaches a classical N\'eel
state that carries only the Marshall sign. Our results show that
imaginary-time propagation conditioned on the configuration gives compact and
interpretable backflow wave functions.
\end{abstract}

\maketitle


The two-dimensional Hubbard model is the minimal model of correlated electrons
in the copper-oxide planes~\cite{hubbard1963,arovas2022,qin2022}. In its
underdoped regime, around $U/t=8$ and hole doping $\delta=1/8$, uniform
$d$-wave states, stripes, and other inhomogeneous states are nearly
degenerate~\cite{leblanc2015,zheng2016,zheng2017,darmawan2018,ido2018,
jiang2019,tocchio2019,qin2020,xu2024,liu2025,roth2025,chen2026stripes,
viteritti2026}, so
the nature of the ground state hinges on small energy differences. Projective
methods filter the ground state by imaginary-time propagation, but for doped
fermions the auxiliary-field and Green-function formulations rely on
constrained-path or fixed-node approximations to control the sign
problem~\cite{bss1981,loh1990,tenhaaf1995,zhang1997,sorella1998,troyer2005}.
The density-matrix renormalization group is most accurate on cylinders of
limited width~\cite{white1992,white1998,Stoudenmire2012}.

\begin{figure}[t]
 \includegraphics[width=\columnwidth]{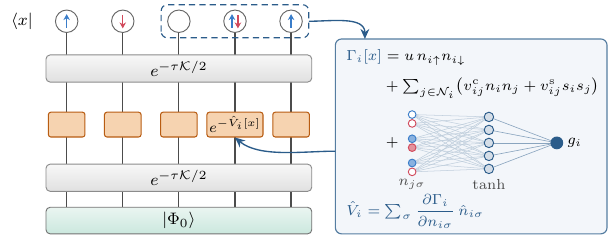}
 \caption{Propagator backflow, Eq.~\eqref{eq:pbf}. The mean-field state
 $|\Phi_0\rangle$ (bottom) is propagated by two configuration-independent
 hopping gates $e^{-\tau\mathcal K/2}$ and one layer of onsite gates
 conditioned on the configuration $x$ being evaluated (top). The occupations
 around site $i$ (dashed box) determine the local function $\Gamma_i$ of
 Eq.~\eqref{eq:gamma}, whose derivatives with respect to the occupations of $i$
 give the field of the gate $e^{-\hat V_i[x]}$. The Jastrow factor $J$ is not
 shown.}
 \label{fig:pbf}
\end{figure}

Variational Monte Carlo (VMC)~\cite{ceperley1977,gros1989,becca2017} avoids
the sign problem by sampling configurations $x$ from $|\Psi(x)|^2$ for an
explicit amplitude $\Psi(x)$, which shifts the difficulty to the
expressiveness of $\Psi$. Slater--Jastrow and projected
Bardeen--Cooper--Schrieffer (BCS) states multiply a mean-field state of fixed
single-particle orbitals by a Jastrow factor. Backflow lets each orbital depend on the
positions of the other electrons and improves Jastrow-projected states of the
Hubbard model~\cite{feynman1956,tocchio2008,tocchio2011,tocchio2016}. Later
backflow constructions~\cite{luo2019,liang2025,zhou2026} and
neural-network quantum states~\cite{carleo2017,nomura2017,moreno2022,liu2024}
have reached high accuracy for the doped Hubbard
model~\cite{gu2025,chen2025hfps,viteritti2026,gu2026pareto,rende2026,
chen2026stripes,chi2026}, on lattices of up to $32\times32$ sites. Variational
auxiliary-field states instead derive the correlations from a short
imaginary-time propagation of a Gaussian state, summed over auxiliary
fields~\cite{sorella2023,levy2024}.

In this Letter, motivated by imaginary-time evolution and backflow, we propose
propagator backflow (\PBF), in which a mean-field state is propagated in
imaginary time with the interaction replaced by the Hartree field of the
configuration $x$ at which $\Psi(x)$ is evaluated, the endpoint of the
propagation. For each $x$ the propagation is then generated by a one-body
operator, which makes the amplitude a single determinant whose orbitals depend
on $x$. One field fixed by $x$ takes the place of the sum over auxiliary
fields, and the propagation itself generates the backflow.
Figure~\ref{fig:pbf} sketches the construction. The \PBF{} amplitude agrees
with that of the exact propagation through second order in imaginary time. The
first process it omits depends on the neighboring occupations, so we let the
field depend on the local environment, first linearly and then through a
neural network, with the same parameters on all sites. Together with the
onsite field, these terms define the levels of a variational hierarchy.

At $U/t=8$ and $\delta=1/8$ the first level, the onsite Hartree field with
optimized parameters, already gives lower energies than Jastrow-backflow
states~\cite{wu2024,marino2022}. On the $8\times8$ lattice the gain from conditioning on the
environment saturates within a $5\times5$ block around each site, and the
networks come within $0.4\%$ of the transformer energy~\cite{gu2025}. At half
filling and $U/t=4$ to 8 the longest-range networks lie within $0.3\%$ of
the numerically exact energies~\cite{anderson2012,qin2016}. At $U/t=6$ and 8
the optimized mean-field state approaches a classical N\'eel state and leaves
the quantum fluctuations to the propagation and the Jastrow factor. On the
$16\times4$ and $16\times6$ lattices, where stripe orders compete, states built on an unpaired
stripe mean-field state with transverse moments give lower energies than those
built on a paired one at every level of the hierarchy, and with the largest
networks they also show stronger stripe order.


\textit{Endpoint-conditioned propagation.}---We write the Hubbard Hamiltonian
on the square lattice with periodic boundary conditions as
\begin{equation}
 H=K+U\sum_i\hat n_{i\uparrow}\hat n_{i\downarrow},\qquad
 K=-t\sum_{\langle ij\rangle\sigma}
   \bigl(c^\dagger_{i\sigma}c^{\phantom\dagger}_{j\sigma}+\mathrm{H.c.}\bigr),
 \label{eq:hubbard}
\end{equation}
where $\langle ij\rangle$ runs over nearest-neighbor bonds and
$\sigma=\uparrow,\downarrow$ labels the spin. Consider the amplitude
$\langle x|e^{-\tau H}|\Phi_0\rangle$ on a configuration $x$ with occupations
$n^x_{i\sigma}\in\{0,1\}$, where the mean-field state $|\Phi_0\rangle$ is a
Gaussian state such as a Slater determinant or a BCS state. We treat the
imaginary-time evolution in the Hartree approximation, in which the mean
densities come from the endpoint occupations $n^x_{i\sigma}$. For each $x$ this
defines the quadratic Hamiltonian
\begin{equation}
 h_x=K+U\sum_i\bigl(n^x_{i\downarrow}\hat n_{i\uparrow}
      +n^x_{i\uparrow}\hat n_{i\downarrow}
      -n^x_{i\uparrow}n^x_{i\downarrow}\bigr)
 \label{eq:hx}
\end{equation}
and the amplitude
\begin{equation}
 \Psi(x)=\langle x|e^{-\tau h_x}|\Phi_0\rangle .
 \label{eq:pbf0}
\end{equation}
Because $h_x$ is quadratic, $e^{-\tau h_x}|\Phi_0\rangle$ is another Gaussian
state~\cite{thouless1960}, and $\Psi(x)$ is a single determinant of propagated
orbitals.

The difference between $H$ and $h_x$ is the remainder
\begin{equation}
 R_x\equiv H-h_x=U\sum_i\bigl(\hat n_{i\uparrow}-n^x_{i\uparrow}\bigr)
 \bigl(\hat n_{i\downarrow}-n^x_{i\downarrow}\bigr),
 \label{eq:remainder}
\end{equation}
which is diagonal in the occupation basis. It is nonzero only on
configurations in which some site differs from $x$ in both spin occupations,
so it vanishes on $x$ and on every configuration one hop away. Hence $\langle x|R_x=\langle x|KR_x=0$, and
\begin{equation}
 \langle x|e^{-\tau H}|\Phi_0\rangle=\Psi(x)
 -\frac{\tau^3}{6}\langle x|K^2R_x|\Phi_0\rangle+O(\tau^4).
 \label{eq:third}
\end{equation}
The first omitted process consists of two hops that, relative to the
endpoint, remove both electrons from a site, bring two electrons onto it, or
reverse its spin. These hops can occur at site $i$
only if its neighbors accept or supply the electrons, which suggests letting
the field on $i$ depend on the occupations around $i$.

\textit{Variational hierarchy.}---The field in $h_x$ changes with every
configuration. A symmetric splitting of $e^{-\tau h_x}$ confines this
dependence to one
diagonal gate between two hopping gates that do not depend on $x$, which
allows fast updates when $x$ changes locally~\cite{SM}. This gives the circuit
sketched in Fig.~\ref{fig:pbf},
\begin{equation}
 \Psi_\theta(x)=J(x)\,
 \langle x|e^{-\tau\mathcal K/2}\,e^{-\hat V[x]}\,e^{-\tau\mathcal K/2}
 |\Phi_0\rangle,
 \label{eq:pbf}
\end{equation}
where $J$ is a Jastrow factor and $\mathcal K$ a quadratic generator, equal
to the hopping $K$ in all calculations below. The field is
$\hat V[x]=\sum_{i\sigma}V_{i\sigma}(x)\,\hat n_{i\sigma}$, and both of its
spin components on site $i$ derive from one scalar function $\Gamma_i$ of the
occupations,
$V_{i\sigma}=\partial\Gamma_i/\partial n_{i\sigma}$ evaluated at $n=n^x$.
Because the splitting is symmetric, Eq.~\eqref{eq:pbf} reproduces
Eq.~\eqref{eq:pbf0} through second order with $\mathcal K=K$,
$\Gamma_i=u\,n_{i\uparrow}n_{i\downarrow}$ with $u=\tau U$, and an onsite
Jastrow term~\cite{SM}. We keep this form and treat $u$ and $\tau$ as
independent variational parameters. The optimized $\tau U$ is of order
one~\cite{SM}, well beyond the short-time regime.

Guided by the remainder, we let $\Gamma_i$ depend also on the occupations of
the sites $\mathcal N_i$ in the first $N_c$ neighbor shells of $i$,
\begin{equation}
 \Gamma_i=u\,n_{i\uparrow}n_{i\downarrow}
 +\sum_{j\in\mathcal N_i}\bigl(v^{\rm c}_{ij}n_in_j+v^{\rm s}_{ij}s_is_j\bigr)
 +g_i ,
 \label{eq:gamma}
\end{equation}
with $n_i=n_{i\uparrow}+n_{i\downarrow}$ and $s_i=n_{i\uparrow}-n_{i\downarrow}$.
Together with $i$, the sites in $\mathcal N_i$ fill the $3\times3$ block around
$i$ for $N_c=2$ and the $5\times5$ block for $N_c=5$. The quadratic terms, with couplings that depend only on the shell, let the
field respond linearly to the charges and spins nearby. The term
$g_i$, the output of a one-hidden-layer tanh network shared by all sites, adds
a nonlinear response to local patterns such as a doublon next to an empty
site. Adding first the quadratic terms and then the network to the onsite term
defines the levels of the hierarchy. We call the first two levels onsite and
quadratic and label the network levels by $N_c$ and the hidden width $h$.
Because all sites share the same couplings, the number of parameters in
$\Gamma$, from one onsite coupling to a few thousand network weights, does not
depend on the lattice size.

The conditioned gate acts between the two hopping gates. A hole or a spin near
site $i$ changes the field on $i$, which reweights the hopping paths through
$i$. This is the correlated motion that backflow describes. By
the Cauchy--Binet identity each determinant is a coherent sum over
intermediate configurations with signed amplitudes and weights that depend on
$x$. Through these weights the backflow can change the sign structure of the
mean-field state.

\begin{figure}[t]
 \includegraphics[width=\columnwidth]{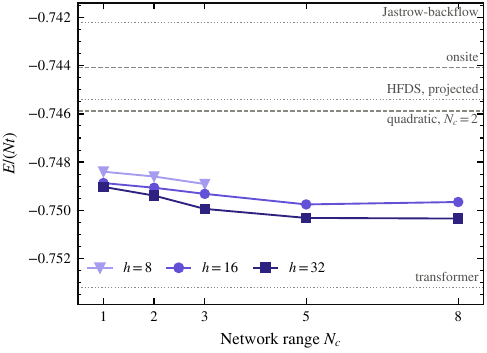}
 \caption{Energy per site on the doped $8\times8$ lattice at $U/t=8$,
 $\delta=1/8$, with a uniform paired mean-field state, versus the network range
 $N_c$ for hidden widths $h=8$, 16, and 32. Horizontal lines mark the onsite
 level, the quadratic level with $N_c=2$, and the reference values of
 Jastrow-backflow VMC~\cite{wu2024}, a translation-projected hidden-fermion
 determinant state (HFDS)~\cite{sharma2026}, and the transformer
 state~\cite{gu2025}. The quadratic terms have the range $N_c$ of the network,
 except at $N_c=1$, where their range is 2. Statistical errors are smaller
 than the symbols.}
 \label{fig:capacity}
\end{figure}

\textit{Calculations.}---The mean-field states are ground states of
\begin{equation}
 \begin{split}
 H_{\rm MF}={}&K-\mu\hat N+\sum_i\epsilon_i\hat n_i
 +2\sum_ip_i\,m_i\hat S^\alpha_i\\
 &+\sum_{\langle ij\rangle}\Delta_{ij}
 \bigl(c^\dagger_{i\uparrow}c^\dagger_{j\downarrow}
 -c^\dagger_{i\downarrow}c^\dagger_{j\uparrow}+{\rm H.c.}\bigr),
 \end{split}
 \label{eq:href}
\end{equation}
where $\mu$ is the chemical potential, $\epsilon_i$ an onsite potential, $m_i$
a staggered field along the spin axis $\alpha$, $\Delta_{ij}$ a singlet
pairing, and $p_i=(-1)^{X_i+Y_i}$ the sublattice sign of site $i$ at
$(X_i,Y_i)$, with $X_i$ along the stripe modulation. Uniform states have
$\epsilon_i=0$ and $m_i=h_{\rm AF}$, and in stripe states $\epsilon_i$ and
$m_i$ depend on $X_i$~\cite{SM}. Unpaired states have $\Delta_{ij}=0$ and
moments along the spin $x$ axis, perpendicular to the quantization axis $z$.
The spin Jastrow factor, which acts on $S^z$, then describes the transverse
fluctuations of the moments~\cite{tocchio2008}. Paired states have $d$-wave
pairing, uniform or modulated with the stripes, and moments along $z$. This
orientation conserves $S^z$, and the BCS state therefore remains a single
determinant~\cite{becca2017}.

The Jastrow factor $J$ contains charge and spin terms that depend only on the
distance between sites, including the onsite term. We sample at fixed numbers
of up and down electrons, which projects the \PBF{} states onto fixed particle
number and $S^z$. All parameters, those of $H_{\rm MF}$ included, are
optimized together by
stochastic reconfiguration~\cite{sorella1998,sorella2001} with the MARCH
update~\cite{gu2025}.


\textit{Propagation beyond Jastrow factors.}---On the doped $8\times8$ lattice
with a uniform paired mean-field state, the onsite field alone gives
$-0.7441t$ per site, below the $-0.7422t$ of Jastrow-backflow VMC with a uniform BCS
state~\cite{wu2024}, in which each orbital is modified explicitly according to
the occupations of neighboring sites~\cite{tocchio2008,tocchio2011}. At
$\tau=0$ the onsite and quadratic terms reduce to onsite and two-body Jastrow
factors~\cite{SM}, which $J$ already contains. Figure~\ref{fig:capacity} shows that with the quadratic
terms at $N_c=2$ the energy decreases further and reaches that of the
translation-projected hidden-fermion determinant state~\cite{sharma2026}.

\textit{Range and capacity of the conditioning.}---The conditioning is short
ranged. The energy decreases up to
$N_c=5$, the $5\times5$ block around each site, and from $N_c=5$ to 8 it stays
the same within errors at $h=16$ and 32. Inside this block the nonlinearity of
the network matters more than its range. At $h=16$, a network that sees
only the nearest neighbors, added to the quadratic terms with $N_c=2$, lowers
the energy about four times as much as extending its range from $N_c=1$ to 8.

A wider network gains more from range. Doubling the width from 16 to 32 lowers
the energy only slightly at $N_c=1$ and several times as much for $N_c\ge3$.
The networks with $h=32$ at $N_c=5$ and 8 both give $-0.7503t$, within
$0.4\%$ of the transformer energy~\cite{gu2025}, the lowest published
variational energy on this lattice.

\begin{figure}[t]
 \includegraphics[width=\columnwidth]{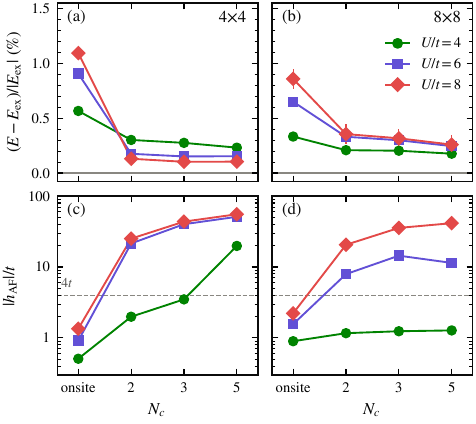}
 \caption{Half filling on the $4\times4$ (left) and $8\times8$ (right)
 lattices at $U/t=4$, 6, and 8, for the onsite field and the networks with
 $N_c=2$, 3, and 5 at $h=16$. (a,b) Relative deviation of the \PBF{} energy
 from exact diagonalization on $4\times4$~\cite{anderson2012} and
 auxiliary-field quantum Monte Carlo (QMC) on $8\times8$~\cite{qin2016}. Error bars on $8\times8$
 include the QMC uncertainty. (c,d) Staggered field $|h_{\rm AF}|$ of the optimized
 mean-field state. The dashed line marks $4t$, half the bandwidth.}
 \label{fig:halffilling}
\end{figure}

\textit{Half filling.}---At half filling, where the sign problem is absent,
auxiliary-field quantum Monte Carlo (QMC) gives numerically exact
energies~\cite{qin2016}. Figure~\ref{fig:halffilling} compares \PBF{} energies
for uniform unpaired mean-field states with the QMC energies on the $8\times8$
lattice and with exact diagonalization on $4\times4$~\cite{anderson2012}, at
$U/t=4$, 6, and 8. With the onsite field the deviation grows with the
interaction, from $0.6$ to $1.1\%$ on $4\times4$ and from $0.3$ to $0.9\%$ on
$8\times8$. At $N_c=5$ it lies between $0.10$ and $0.26\%$ at every coupling.

Figure~\ref{fig:halffilling}(c,d) shows the staggered field of the optimized mean-field state. With only the
onsite field, $|h_{\rm AF}|$ is of the order of the hopping. At $U/t=6$ and 8
it rises well above half the bandwidth, $4t$, once the network is added, and it
varies with $N_c$ while the energy in Fig.~\ref{fig:halffilling}(a,b) hardly
changes. For $|h_{\rm AF}|\gg4t$ the mean-field state is, to first order in
$t/h_{\rm AF}$, $1-K/(2|h_{\rm AF}|)$ applied to a classical N\'eel state,
which to this order equals $e^{-K/(2|h_{\rm AF}|)}$ applied to it~\cite{SM}. This factor and the first hopping gate together propagate the
N\'eel state for the time $\tau/2+1/(2|h_{\rm AF}|)$. Since $1/|h_{\rm AF}|$ is
small compared with $\tau$~\cite{SM}, the energy depends only weakly on
$h_{\rm AF}$. The optimization thus moves the quantum fluctuations from the
mean-field state into the propagation and the Jastrow factor.
$|h_{\rm AF}|$ remains near $t$ for $U/t=4$ on $8\times8$. The deviation from
QMC at $N_c=5$ is about $0.18\%$ and comparable to those at $U/t=6$ and 8.

A classical N\'eel state with moments along the spin $x$ axis, projected onto
fixed $S^z$, has equal weight on every spin configuration with one electron
per site. With fermion operators ordered by site, it carries only the Marshall
sign $(-1)^{N^A_\downarrow}$~\cite{marshall1955}, where $N^A_\downarrow$
counts the down spins on one sublattice. The magnitudes of the
spin-configuration amplitudes then come from $J(x)$ and the propagation. The
charge fluctuations arise only from the propagation. A hop in the first gate creates a doublon--hole pair, the conditioned
gate weights it according to the endpoint environment, and a hop in the second
gate removes it. This is superexchange with an amplitude that depends on the
environment.

\begin{figure}[t]
 \includegraphics[width=\columnwidth]{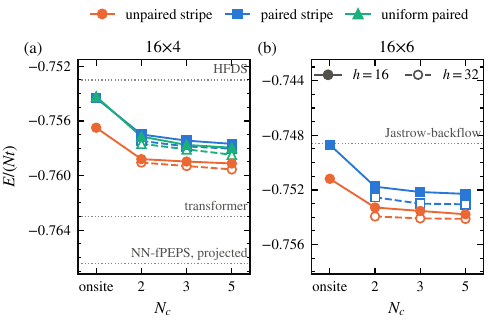}
 \caption{Energy per site versus $N_c$ on the (a) $16\times4$ and
 (b) $16\times6$ lattices at $U/t=8$, $\delta=1/8$, for unpaired and paired
 stripe mean-field states and, on $16\times4$, a uniform paired one. Filled
 symbols and solid lines show the onsite field and the networks with $h=16$,
 open symbols and dashed lines the networks with $h=32$. Horizontal lines give
 reference values. On $16\times4$
 these are those of the hidden-fermion determinant state (HFDS)~\cite{moreno2022}, the
 transformer state~\cite{gu2025}, and the symmetry-projected neural
 tensor-network state (NN-fPEPS)~\cite{chen2026stripes}, which has the lowest
 published variational energy on this lattice. On $16\times6$ the line is that of
 Jastrow-backflow VMC~\cite{marino2022}.
 Statistical errors are smaller than the symbols.}
 \label{fig:stripe-energies}
\end{figure}

\textit{Stripes.}---We further study the stripe order reported at $U/t=8$ and
$\delta=1/8$~\cite{zheng2017,jiang2019,qin2020}. On the $16\times4$ and
$16\times6$ lattices we start from mean-field states with a modulated
antiferromagnetic moment and onsite potential, either unpaired with transverse
moments or with $d$-wave pairing and moments along $z$. These fields are
initialized with the stripe period $\lambda=8$. They take independent values on
each column and are optimized together with the backflow parameters. On
$16\times4$ we also consider a uniform paired state.
Figure~\ref{fig:stripe-energies} shows that the unpaired stripe is lowest in
energy at every level of the hierarchy on both lattices. The networks lower
the energy of the paired stripe more and narrow the difference. The onsite
level already selects the mean-field state that the largest networks favor.
Among the paired states on $16\times4$, the uniform state lies slightly below
the stripe once the networks are added.

\begin{figure}[t]
 \includegraphics[width=\columnwidth]{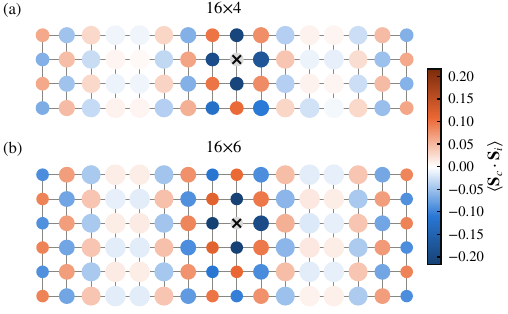}
 \caption{Unpaired stripe with $N_c=5$ and $h=32$ on the (a) $16\times4$ and
 (b) $16\times6$ lattices. The circle area is proportional to the hole density
 $1-\langle n_i\rangle$, and the color gives the spin correlation
 $\langle\mathbf S_c\cdot\mathbf S_i\rangle$ with a reference site $c$ (cross)
 in an antiferromagnetic domain.}
 \label{fig:stripes}
\end{figure}

Figure~\ref{fig:stripes} shows the unpaired stripe, the state of lowest
energy, with $N_c=5$ and $h=32$. It keeps the period $\lambda=8$, and the
stripes are bond centered. The hole density peaks on two neighboring columns.
Across them the checkerboard of $\langle\mathbf S_c\cdot\mathbf S_i\rangle$
reverses, which marks a $\pi$ phase shift of the antiferromagnetic order. The
paired stripe has the same structure, with a weaker charge modulation and
weaker spin correlations~\cite{SM}.

As on the $8\times8$ lattice, the onsite field with the unpaired stripe gives
lower energies than Jastrow-backflow VMC on the $16\times6$ and $16\times16$
lattices~\cite{marino2022,wu2024,SM}. With the networks and about $10^3$
variational parameters, the energies on $16\times4$ and $16\times16$,
$-0.7595t$ and $-0.7537t$, are comparable to those of hierarchical and
tensor backflow~\cite{zhou2026,zhou2024,liang2025}, which also build the backflow
from local processes and use $10^5$ to $10^7$ parameters. The lowest published variational energies, from
symmetry-projected neural tensor networks, lie $0.8$ to $0.9\%$
lower~\cite{chen2026stripes,chi2026}.


\textit{Discussion.}---Propagator backflow derives the configuration
dependence of the orbitals from an imaginary-time propagation conditioned on
its endpoint. The conditioned fields are local and shared by all sites, which
keeps the state compact. The propagation gives each part a direct physical
meaning. At half filling and strong coupling,
for example, the optimization brings the mean-field state close to a classical
N\'eel state and moves the quantum fluctuations into the propagation and the
Jastrow factor.

Each part of Eq.~\eqref{eq:pbf} can be extended while every amplitude remains
one determinant or Pfaffian. Replacing the mean-field state by a pair-product
state with a free pair function~\cite{misawa2019}, which Gaussian gates map
onto another pair-product state, allows pairing together with transverse
moments. This
would separate the effects of pairing and of the orientation of the moments,
both of which differ between our two stripe mean-field states. For the
conditioned field, increasing the width still lowers the energy after the
range has saturated, which calls for more expressive networks, such as deeper
local ones or a single translation-equivariant network that outputs the fields
on all sites at once. For the hopping gates, $\mathcal K$ can carry
variational parameters, as the one-body propagators do in variational
auxiliary-field states~\cite{sorella2023,levy2024}. Further conditioned layers lead to a
broader class of configuration-conditioned fermionic Gaussian
circuits~\cite{SM}.

\begin{acknowledgments}
Z.~L. is supported by the Deutsche Forschungsgemeinschaft (DFG, German
Research Foundation) through Project-ID 258499086 -- SFB 1170 and through the
W\"urzburg--Dresden Cluster of Excellence on Complexity, Topology and Dynamics
in Quantum Matter -- ctd.qmat, Project-ID 390858490 -- EXC 2147. The authors
acknowledge computational resources provided by the Julia 2 cluster of the
Julius-Maximilians-Universit\"at W\"urzburg. The Julia 2 system was funded by
the DFG as a Forschungsgro\ss ger\"at nach Art.~91b GG under project number
INST 93/1145-1 FUGG. We used GPT-6.1 (OpenAI) and Claude Opus 5.5 (Anthropic)
to implement and run the numerical calculations and to prepare the draft and
the figures. The authors directed the use of these tools and take full
responsibility for the content of this Letter.
\end{acknowledgments}

%

\end{document}


\title{Supplemental Material for ``Propagator Backflow: Fermionic Wave
Functions from Configuration-Conditioned Imaginary-Time Evolution''}

\author{Zhaochen Liu}
\email[]{zhaochen.liu@uni-wuerzburg.de}
\affiliation{Institut f\"ur Theoretische Physik und Astrophysik,
 Julius-Maximilians-Universit\"at W\"urzburg, Am Hubland, Campus S\"ud,
 97074 W\"urzburg, Germany}
\affiliation{W\"urzburg--Dresden Cluster of Excellence ctd.qmat,
 97074 W\"urzburg and 01062 Dresden, Germany}
\author{Lu Zhang}
\affiliation{Department of Physics, Hong Kong University of Science and
 Technology, Clear Water Bay, Hong Kong, China}

\maketitle

\tableofcontents

This Supplemental Material is organized as follows. Section~\ref{sec:projection}
derives the endpoint-conditioned propagation, its agreement with the exact
propagation through second order, and the Jastrow compensation of the
Hartree double counting.
Section~\ref{sec:state} defines the variational state, its determinant form and
path expansion, the local function with its limit $\tau=0$, the mean-field
states, and the classical N\'eel limit at half filling.
Section~\ref{sec:methods} describes the fast updates, the derivatives, the
sampling, and the optimization protocols. Section~\ref{sec:results} lists all
energies with reference values and shows the optimization histories, the
numbers of variational parameters, the optimized parameters, and the
structure of the stripes. Section~\ref{sec:circuits} places propagator backflow
in a broader class of configuration-conditioned Gaussian circuits.

\section{Endpoint-conditioned propagation}
\label{sec:projection}

\subsection{Endpoint Hartree propagation and its leading error}
\label{sec:omitted}
We write the Hubbard Hamiltonian as $H=K+H_U$, with
\begin{equation}
 K=-t\sum_{\langle ij\rangle\sigma}
 \bigl(c^\dagger_{i\sigma}c^{\phantom\dagger}_{j\sigma}+{\rm H.c.}\bigr)
 =\sum_{ij\sigma}T_{ij}c^\dagger_{i\sigma}c^{\phantom\dagger}_{j\sigma},
 \qquad
 H_U=U\sum_i\hat n_{i\uparrow}\hat n_{i\downarrow}.
\end{equation}
A configuration $x$ fixes the occupations $n^x_{i\sigma}\in\{0,1\}$, and
$|x\rangle$ is the corresponding Fock state. The exact amplitude
$\langle x|e^{-\tau H}|\Phi_0\rangle$ of a Gaussian mean-field state is hard
to evaluate because $H_U$ couples the up and down electrons at every
intermediate time. At the end of the propagation, however, the occupations
are those of $x$. We use them to replace the interaction by its Hartree form about the endpoint,
\begin{equation}
 H_U^{\rm H}[x]=U\sum_i\bigl(n^x_{i\downarrow}\hat n_{i\uparrow}
 +n^x_{i\uparrow}\hat n_{i\downarrow}-n^x_{i\uparrow}n^x_{i\downarrow}\bigr),
 \label{eq:hartree}
\end{equation}
in which an electron on site $i$ feels the opposite-spin occupation of $x$ on
$i$, whatever the instantaneous occupations are. For each $x$ the operator
$h_x=K+H_U^{\rm H}[x]$ is quadratic up to a scalar, and its difference from
$H$ is the remainder
\begin{equation}
 H-h_x=U\sum_i\bigl(\hat n_{i\uparrow}-n^x_{i\uparrow}\bigr)
 \bigl(\hat n_{i\downarrow}-n^x_{i\downarrow}\bigr)\equiv R_x .
 \label{eq:remainder}
\end{equation}
It is diagonal in the occupation basis. On a configuration $y$ it takes the
value
\begin{equation}
 R_x(y)=U\sum_i\omega_i(x,y),\qquad
 \omega_i(x,y)=\bigl(n^y_{i\uparrow}-n^x_{i\uparrow}\bigr)
 \bigl(n^y_{i\downarrow}-n^x_{i\downarrow}\bigr)\in\{-1,0,1\},
 \label{eq:remaindervalue}
\end{equation}
which is the error of the Hartree energy of $y$ computed with the occupations
of $x$. A site contributes only if both of its spin occupations differ
between $x$ and $y$.

The two amplitudes differ by
\begin{equation}
 \langle x|e^{-\tau H}|\Phi_0\rangle-\langle x|e^{-\tau h_x}|\Phi_0\rangle
 =\sum_{r\ge1}\frac{(-\tau)^r}{r!}\,
 \langle x|\bigl(H^r-h_x^r\bigr)|\Phi_0\rangle .
\end{equation}
Three properties of $R_x$ control the low orders.
(i) Since $\omega_i(x,x)=0$, the remainder vanishes on $x$, and
$\langle x|R_x=0$.
(ii) A hop of a $\sigma$ electron between neighboring sites $j$ and $k$
changes only $n_{j\sigma}$ and $n_{k\sigma}$. No site then changes both of
its spin occupations, and every $\omega_i$ vanishes on the configurations one
hop away from $x$. The bra
$\langle x|K=\sum_yK_{xy}\langle y|$ contains only such $y$, hence
$\langle x|KR_x=0$.
(iii) $H_U^{\rm H}[x]$ is diagonal, with
$\langle y|H_U^{\rm H}[x]=E^{\rm H}_x(y)\langle y|$, so (i) and (ii) give
$\langle x|h_xR_x=\langle x|KR_x+E^{\rm H}_x(x)\langle x|R_x=0$.

Writing $\langle x|H^r=\langle x|H^{r-1}H$ with $H=h_x+R_x$ gives
\begin{equation}
 \begin{aligned}
 \langle x|H&=\langle x|(h_x+R_x)=\langle x|h_x,\\
 \langle x|H^2&=\langle x|h_x(h_x+R_x)=\langle x|h_x^2,\\
 \langle x|H^3&=\langle x|h_x^2(h_x+R_x)
 =\langle x|h_x^3+\langle x|h_x^2R_x
 =\langle x|h_x^3+\langle x|K^2R_x .
 \end{aligned}
\end{equation}
The first line uses (i) and the second (iii). In the third we expand
$h_x^2=K^2+KH_U^{\rm H}[x]+H_U^{\rm H}[x]K+H_U^{\rm H}[x]^2$. The second
term gives $\sum_yK_{xy}E^{\rm H}_x(y)R_x(y)\langle y|$, which vanishes by
(ii), and the last two give multiples of $\langle x|KR_x$ and
$\langle x|R_x$, which vanish by (ii) and (i). Only $K^2$ survives, and
\begin{equation}
 \langle x|e^{-\tau H}|\Phi_0\rangle
 =\langle x|e^{-\tau h_x}|\Phi_0\rangle
 -\frac{\tau^3}{6}\,\langle x|K^2R_x|\Phi_0\rangle+O(\tau^4)
 \label{eq:third}
\end{equation}
for every mean-field state and every configuration.

The $\tau^3$ term involves the configurations $y$ two hops away from $x$ on
which $R_x(y)\neq0$. Such a $y$ differs from $x$ on some site $i$ in both spin
occupations. It is connected to $x$ by one up hop, between $i$ and a neighbor
$j$, and one down hop, between $i$ and a neighbor $k$, where $j=k$ is allowed. We read
$\langle x|K^2|y\rangle$ as the propagation from $y$ to $x$. Three cases
arise.
\begin{itemize}
\item[(a)] \emph{Doublon.} Site $i$ is empty in $x$ and doubly occupied in
$y$, and $\omega_i=+1$. The two electrons leave $i$ for $j$ and $k$, which
in $x$ hold an up and a down electron, respectively. The Hartree energy
of $y$ vanishes on $i$, because $x$ has no electron there, whereas the true
energy is $U$.
\item[(b)] \emph{Hole.} Site $i$ is doubly occupied in $x$ and empty in $y$,
and $\omega_i=+1$. The two electrons arrive from $j$ and $k$, which in
$x$ hold no up and no down electron, respectively. The Hartree energy of $y$
on $i$ is $-U$, whereas the true energy is zero.
\item[(c)] \emph{Spin reversal.} Site $i$ holds a $\sigma$ electron in $x$
and a $\bar\sigma$ electron in $y$, and $\omega_i=-1$. The $\bar\sigma$
electron leaves $i$ for $k$, which in $x$ holds a $\bar\sigma$ electron, and a
$\sigma$ electron arrives from $j$, which in $x$ holds no $\sigma$ electron.
The Hartree energy of $y$ on $i$ is $U$, whereas the true energy is
zero. For $j=k$ this is the exchange of opposite spins on the bond $ij$,
whose two orderings pass through a doublon--hole pair on the bond.
\end{itemize}
The two hops can occur in either order, with the same sign, so
$\langle x|K^2|y\rangle=2t^2\zeta_{xy}$ with $\zeta_{xy}=\pm1$. Collecting
the configurations of cases (a) to (c) at site $i$ in $\mathcal Y_i(x)$ gives
\begin{equation}
 \langle x|K^2R_x|\Phi_0\rangle
 =2Ut^2\sum_i\sum_{y\in\mathcal Y_i(x)}\omega_i(x,y)\,\zeta_{xy}\,
 \Phi_0(y).
 \label{eq:omitted}
\end{equation}
A move on a bond in which both sites change both occupations, an exchange or
the hop of a doublon, appears once for each site.

Which of the cases (a) to (c) occur at site $i$ is decided by the occupations
of $i$ and its four neighbors in $x$. The $\tau^3$ term is thus a sum over
sites, each term depending on the occupations around its site, whereas the
Hartree field $Un^x_{i\bar\sigma}$ depends on site $i$ alone. This motivates
the environment-dependent field of the main text. At higher orders longer
hopping paths enter, and the relevant environment grows.

\subsection{Symmetric splitting and Hartree double counting}
\label{sec:split}
The field in $h_x$ changes with every configuration. Propagating with
$e^{-\tau h_x}$ would require new orbitals for each $x$, and a local move
would change all of them. A Trotter splitting confines the dependence on
$x$ to one diagonal gate between two hopping gates that do not depend on $x$,
which allows fast updates when $x$ changes locally, as
Sec.~\ref{sec:updates} describes. We use the symmetric splitting because its
error starts at order $\tau^3$, the order of the process of
Eq.~\eqref{eq:omitted}. The asymmetric splitting already errs at order
$\tau^2$, through the commutator of the hopping and the field.

Let $N_d(x)=\sum_in^x_{i\uparrow}n^x_{i\downarrow}$ be the number of doublons
and $B_x=U\sum_{i\sigma}n^x_{i\bar\sigma}\hat n_{i\sigma}$. Then
$h_x=K+B_x-UN_d(x)$ and
\begin{equation}
 e^{-\tau h_x}
 =e^{\tau UN_d(x)}\,e^{-\tau K/2}e^{-\tau B_x}e^{-\tau K/2}
 +O(\tau^3).
 \label{eq:split}
\end{equation}
The splitting error starts at order $\tau^3$ with the double commutators
$[K,[K,B_x]]$ and $[B_x,[B_x,K]]$. Commutators of quadratic operators are
quadratic, so this error keeps the propagation Gaussian for each $x$,
whereas the process of Eq.~\eqref{eq:omitted} is an interaction effect. The
operator product in Eq.~\eqref{eq:split} is the circuit of the main text,
\begin{equation}
 e^{-\tau K/2}\,e^{-\hat V[x]}\,e^{-\tau K/2},\qquad
 \hat V[x]=\sum_aV_a(x)\,\hat n_a ,
 \label{eq:circuit}
\end{equation}
where $a=(i,\sigma)$ labels the spin orbitals. Its field
$V_{i\sigma}=u\,n^x_{i\bar\sigma}$ follows from
$\Gamma_i=u\,n_{i\uparrow}n_{i\downarrow}$ with $u=\tau U$.

The scalar $e^{\tau UN_d(x)}$ corrects the Hartree double counting. It
depends on the configuration and is represented exactly by the onsite
coefficient of the charge Jastrow factor, Eq.~\eqref{eq:jastrow}. At fixed
particle number and mean density $\rho$,
\begin{equation}
 \sum_i(n_i-\rho)^2=2N_d(x)+N_e(1-2\rho)+N_s\rho^2 ,
\end{equation}
so the onsite charge coefficient $W^{\rm c}_0$ gives $e^{W^{\rm c}_0N_d(x)}$
up to a constant, and $W^{\rm c}_0=\tau U$ provides the compensation. With
$u=W^{\rm c}_0=\tau U$ the circuit reproduces Eq.~\eqref{eq:third} through
second order. The splitting fixes the form of the circuit. In the
variational state $u$, $\tau$, and the Jastrow coefficients are optimized
independently. The optimized $\tau U$, given in
Sec.~\ref{sec:parameters}, is of order one, beyond the short-time regime of
the expansion.

\section{Variational state}
\label{sec:state}

\subsection{Amplitude, determinant form, and path expansion}
\label{sec:amplitude}
The variational amplitude is
\begin{equation}
 \Psi(x)=J(x)\,\langle x|e^{-\tau K/2}\,e^{-\hat V[x]}\,e^{-\tau K/2}
 |\Phi_0\rangle ,
 \label{eq:pbfsm}
\end{equation}
the amplitude of the main text with $\mathcal K=K$. With
$n_i=n_{i\uparrow}+n_{i\downarrow}$, $s_i=n_{i\uparrow}-n_{i\downarrow}$,
$\delta n_i=n_i-\rho$, and $\rho=N_e/N_s$, the Jastrow factor is
\begin{equation}
 J(x)=\exp\Bigl[\tfrac12\sum_{ij}W^{\rm c}_{r(ij)}\,\delta n_i\,\delta n_j
 +\tfrac12\sum_{ij}W^{\rm s}_{r(ij)}\,s_is_j\Bigr],
 \label{eq:jastrow}
\end{equation}
where $r(ij)$ labels the distance class of the pair $(i,j)$. Pairs with the
same minimal-image distance form one class, and $r=0$ is the onsite class.
At fixed $N_\uparrow$ and $N_\downarrow$ a common shift of all $W^{\rm c}_r$
or of all $W^{\rm s}_r$ changes $J$ only by a constant factor, and
$\sum_is_i^2$ equals $-\sum_i\delta n_i^2$ up to a constant. We therefore
omit $W^{\rm c}$ and $W^{\rm s}$ of the farthest class and $W^{\rm s}_0$.

Let $|\Phi_0\rangle=\prod_{n=1}^{N}\gamma^\dagger_n|0\rangle$ with $N=N_e$
occupied orbitals $\gamma^\dagger_n=\sum_a(Q_0)_{an}c^\dagger_a$. For a quadratic operator
$\hat q=\sum_{ab}q_{ab}c^\dagger_ac^{\phantom\dagger}_b$ one has
$e^{-\hat q}c^\dagger_ae^{\hat q}=\sum_bc^\dagger_b(e^{-q})_{ba}$ and
$e^{-\hat q}|0\rangle=|0\rangle$, so
\begin{equation}
 e^{-\hat q}|\Phi_0\rangle=\prod_{n=1}^{N}
 \Bigl(\sum_a\bigl(e^{-q}Q_0\bigr)_{an}c^\dagger_a\Bigr)|0\rangle
\end{equation}
is again a Slater determinant~\cite{thouless1960}. Applying this to the three
gates of Eq.~\eqref{eq:pbfsm} gives
\begin{equation}
 \Psi(x)=J(x)\,\det\bigl[P_x\,A\,D(x)\,A\,Q_0\bigr],\qquad
 A=e^{-\tau T/2},\qquad
 D(x)=\operatorname{diag}\bigl(e^{-V_a(x)}\bigr),
 \label{eq:det}
\end{equation}
where $T$ acts identically on both spins and $P_x$ selects the rows $a$
occupied in $x$.

The conditioned gate is diagonal in the occupation basis. Inserting a
complete set of configurations $z$ next to it gives
\begin{equation}
 \Psi(x)=J(x)\sum_z\langle x|e^{-\tau K/2}|z\rangle\,e^{-V_x(z)}\,
 \langle z|e^{-\tau K/2}|\Phi_0\rangle ,
 \label{eq:paths}
\end{equation}
with $V_x(z)=\sum_aV_a(x)\,n^z_a$ the field of the endpoint evaluated on the
intermediate configuration $z$. In the determinant~\eqref{eq:det} this is
the Cauchy--Binet expansion
\begin{equation}
 \det\bigl[P_x\,A\,D(x)\,A\,Q_0\bigr]=\sum_S\det\bigl[(P_xA)_{\cdot S}\bigr]
 \prod_{a\in S}e^{-V_a(x)}\,\det\bigl[(AQ_0)_{S\cdot}\bigr]
\end{equation}
over the sets $S$ of $N$ spin orbitals, each of which is the occupation of
one $z$. Each term is the amplitude of the hopping paths from $\Phi_0$
through $z$ to $x$. Its weight $e^{-V_x(z)}$ is positive, but the hopping
amplitudes of different intermediate configurations carry different signs.
Since the weights depend on $x$, the interference between the paths varies
with the configuration, and the conditioned gate can change the sign of
$\Psi(x)$. For the paired states the same expansion holds after a
particle-hole transformation of the down spins.

\subsection{Local function}
\label{sec:gamma}
The local function is
\begin{equation}
 \Gamma_i=u\,n_{i\uparrow}n_{i\downarrow}
 +\sum_{j\in\mathcal N^{\rm q}_i}\bigl(v^{\rm c}_{r(ij)}n_in_j
 +v^{\rm s}_{r(ij)}s_is_j\bigr)+g_i ,
 \qquad
 V_{i\sigma}(x)=\left.\frac{\partial\Gamma_i}{\partial n_{i\sigma}}
 \right|_{n_{j\neq i}\ {\rm fixed},\ n=n^x},
 \label{eq:gamma}
\end{equation}
where $\mathcal N^{\rm q}_i$ contains the sites in the first $N_c^{\rm q}$
distance classes around $i$. These classes are the neighbor shells of the
main text.

The onsite
and quadratic terms give
$V_{i\sigma}=u\,n_{i\bar\sigma}+\sum_jv^{\rm c}_{r(ij)}n_j
+\sigma\sum_jv^{\rm s}_{r(ij)}s_j$ with $\sigma=\pm1$, which are also the
derivatives of the global function
$\Gamma_{\rm q}=u\sum_in_{i\uparrow}n_{i\downarrow}+\frac12\sum_i
\sum_{j\in\mathcal N^{\rm q}_i}
(v^{\rm c}_{r(ij)}n_in_j+v^{\rm s}_{r(ij)}s_is_j)$. The network term is
\begin{equation}
 g_i=\sum_{\mu=1}^{h}v_\mu\tanh z_{i\mu},\qquad
 z_{i\mu}=b_\mu+\sum_{k=1}^{d}W_{\mu k}\,\xi_{ik},
 \label{eq:network}
\end{equation}
where $\bm\xi_i$ contains the $d=2+2|\mathcal N_i|$ shifted occupations
$n_{j\sigma}-1/2$ of $i$ and of the sites $\mathcal N_i$ in its first $N_c$
distance classes, in a fixed geometric order. The same weights are used at
every site, and no further symmetry is imposed on them. The field of the
network term is
\begin{equation}
 V^{g}_{i\sigma}=\sum_\mu v_\mu\,\operatorname{sech}^2z_{i\mu}\,W_{\mu,i\sigma},
\end{equation}
where $W_{\mu,i\sigma}$ is the input weight of $n_{i\sigma}$.

On large lattices $N_c=1$, 2, 3, 5, and 8 include the squared distances up to
1, 2, 4, 8, and 13, that is 4, 8, 12, 24, and 44 sites, so $N_c=2$ covers the
$3\times3$ block around $i$ and $N_c=5$ the $5\times5$ block. Along the
four-site direction of the $4\times4$ and $16\times4$ lattices the
displacements $\pm2$ reach the same site, which is counted once. There
$N_c=2$, 3, and 5 include 8, 11, and 19 sites on $16\times4$ and 8, 10, and
15 sites on $4\times4$, where $N_c=5$ covers the whole lattice. The quadratic terms have the range of the network,
$N_c^{\rm q}=N_c$, except on the $8\times8$ lattice for $N_c=1$, where
$N_c^{\rm q}=2$. The network has $h(d+2)$
parameters and the quadratic terms $2N_c^{\rm q}$, independent of the lattice
size.

The field on $i$ is the derivative of the function centered on $i$, taken at
fixed occupations of the environment. Differentiating the sum
$\sum_j\Gamma_j$ instead would add the terms $\partial\Gamma_j/\partial n_{i\sigma}$
of all sites $j$ whose environment contains $i$.
For the quadratic terms this only rescales $v^{\rm c}$ and $v^{\rm s}$, but
for the network it defines a different field. The center derivative keeps
the field on $i$ a function of the neighborhood of $i$ alone, which matches
the site-by-site structure of the $\tau^3$ term in Eq.~\eqref{eq:omitted}.

\paragraph{The limit $\tau=0$.}
At $\tau=0$ the conditioned gate acts on $x$ itself, and
$\Psi(x)=J(x)\,e^{-V_x(x)}\,\Phi_0(x)$ with $V_x(x)=\sum_an^x_aV_a(x)$. The
onsite and quadratic terms are homogeneous of second degree in the
occupations, so for them $V_x(x)=2\Gamma_{\rm q}(x)$, which gives a Jastrow
factor of the form that $J$ already contains. For the network term $V_x(x)$ is a nonlinear
function of the occupations around each site, and at $\tau=0$ a state with a
network is the mean-field state multiplied by a neural-network Jastrow factor
of range $N_c$. At $\tau\neq0$ the conditioned gate weights the intermediate
configurations of Eq.~\eqref{eq:paths}, and the energy that the onsite and
quadratic terms gain beyond $J$ comes from the propagation.

\subsection{Lattices and unpaired mean-field states}
\label{sec:unpaired}
All lattices have periodic boundary conditions. At half filling we use the
$4\times4$ and $8\times8$ lattices with $N_\uparrow=N_\downarrow=N_s/2$. At
$\delta=1/8$ we use the $8\times8$, $16\times4$, $16\times6$, and
$16\times16$ lattices with $N_\uparrow=N_\downarrow=28$, 28, 42, and 112.
Site $i$ has coordinates $(X_i,Y_i)$ and sublattice sign
$p_i=(-1)^{X_i+Y_i}$. On the stripe lattices the column coordinate
$X_i=0,\dots,15$ runs along the stripe modulation.

The unpaired mean-field states are ground states of
\begin{equation}
 H_{\rm MF}=-t\sum_{\langle ij\rangle\sigma}
 \bigl(c^\dagger_{i\sigma}c^{\phantom\dagger}_{j\sigma}+{\rm H.c.}\bigr)
 +\sum_i\epsilon_i\hat n_i
 +\sum_ip_i\,m_i
 \bigl(c^\dagger_{i\uparrow}c^{\phantom\dagger}_{i\downarrow}
 +c^\dagger_{i\downarrow}c^{\phantom\dagger}_{i\uparrow}\bigr).
 \label{eq:hunpaired}
\end{equation}
The last term equals $2\sum_ip_im_iS^x_i$, a staggered field
perpendicular to the quantization axis $z$. The occupied orbitals of the
ground state of $H_{\rm MF}$ with $N_e$ electrons form the $2N_s\times N_e$
matrix $Q_0$.

For the uniform state at half filling, $\epsilon_i=0$ and $m_i=h_{\rm AF}$.
In the eigenbasis of $S^x$ the field is a staggered Zeeman field, and for
both spin directions the spectrum is $\pm\sqrt{\epsilon_{\bm k}^2+h_{\rm AF}^2}$
on the magnetic Brillouin zone, with
$\epsilon_{\bm k}=-2t(\cos k_x+\cos k_y)$. The two bands are separated by
the gap $2|h_{\rm AF}|$, and at $N_e=N_s$ the lower band is completely
filled. In the stripe states $\epsilon_i$ and $m_i$ depend only on the
column $X_i$. The onsite potential has zero mean over the columns, so the 16
columns carry 15 potential and 16 staggered-field parameters, 31 in total. The stripe
period enters only through their initial values.

Sampling at fixed $N_\uparrow$ and $N_\downarrow$ evaluates
$\langle x|\Phi_0\rangle$ only within one $S^z$ sector, so the state used is
the projection $\mathcal P_{S^z}|\Phi_0\rangle$. The projected state is
invariant under spin rotations about $z$, and its single-site transverse
moments vanish. The antiferromagnetic order of the variational states
therefore appears in their spin correlations, defined in
Sec.~\ref{sec:structure}.

\subsection{Paired mean-field states}
\label{sec:paired}
The paired mean-field states are ground states of
\begin{equation}
 H_{\rm MF}=-t\sum_{\langle ij\rangle\sigma}
 \bigl(c^\dagger_{i\sigma}c^{\phantom\dagger}_{j\sigma}+{\rm H.c.}\bigr)
 +\sum_i(\epsilon_i-\mu)\hat n_i
 +\sum_ip_i\,m_i\bigl(\hat n_{i\uparrow}-\hat n_{i\downarrow}\bigr)
 +\sum_{\langle ij\rangle}\Delta_{ij}
 \bigl(c^\dagger_{i\uparrow}c^\dagger_{j\downarrow}
 -c^\dagger_{i\downarrow}c^\dagger_{j\uparrow}+{\rm H.c.}\bigr).
 \label{eq:hpaired}
\end{equation}
The staggered field now points along $z$, and the pairing is a spin singlet
on nearest-neighbor bonds. The uniform $d$-wave state on the $8\times8$ and
$16\times4$ lattices has $\epsilon_i=0$, $m_i=h_{\rm AF}$, and
$\Delta_{ij}=\Delta$ on horizontal and $-\Delta$ on vertical bonds. In the
paired stripes on the $16\times4$ and $16\times6$ lattices each column has its
own $\epsilon_i$, with zero mean over the columns, its own $m_i$, and its own
pairing amplitudes, of either sign, on the bonds along and across the
modulation. Together with $\mu$ these are 64 parameters.

\subsection{Large-field limit at half filling}
\label{sec:neel}
For $|h_{\rm AF}|\gg4t$ the occupied orbitals of the uniform unpaired state
become the localized spinors
$\chi_i=(|i\uparrow\rangle-\varsigma p_i|i\downarrow\rangle)/\sqrt2$, one per
site, with $\varsigma={\rm sgn}(h_{\rm AF})$. The filled lower band is then the
classical N\'eel state
\begin{equation}
 |N_x\rangle=\prod_i\frac{c^\dagger_{i\uparrow}-\varsigma p_ic^\dagger_{i\downarrow}}{\sqrt2}\,|0\rangle ,
\end{equation}
with moments along $\pm x$. To first order in $t/h_{\rm AF}$ the hopping
mixes each occupied spinor with the empty spinors on the neighboring sites,
with the energy denominator $2|h_{\rm AF}|$. Within the occupied band $K$
acts on $|N_x\rangle$ only through its trace, which vanishes because $T$ has
no onsite elements. Hence
\begin{equation}
 |\Phi_0\rangle=\Bigl(1-\frac{K}{2|h_{\rm AF}|}\Bigr)|N_x\rangle
 +O\bigl(t^2/h_{\rm AF}^2\bigr)
 =e^{-K/(2|h_{\rm AF}|)}\,|N_x\rangle+O\bigl(t^2/h_{\rm AF}^2\bigr).
\end{equation}
In the circuit the mean-field state and the first hopping gate combine into
$e^{-[\tau/2+1/(2|h_{\rm AF}|)]K}|N_x\rangle$. For $|h_{\rm AF}|\gg1/\tau$ the
dressing of the classical state adds little to the propagation time of the
first hopping gate, and the energy depends only weakly on
$h_{\rm AF}$. In this regime the mean-field state is the classical N\'eel
state up to corrections of order $t/|h_{\rm AF}|$, and the quantum
fluctuations come from the hopping gates, the conditioned gate, and $J$.
Figure~3(c,d)
of the main text shows which optimized states reach this regime, and
Sec.~\ref{sec:parameters} compares their $\tau$ with $1/|h_{\rm AF}|$.

With fermion operators ordered by site, $|N_x\rangle$ expands over the
configurations $x$ with one electron per site, with amplitudes
$2^{-N_s/2}\prod_{i\in I_\downarrow(x)}(-\varsigma p_i)$. At fixed $N_\downarrow$ each
amplitude equals $(-1)^{N^A_\downarrow(x)}$ up to a global constant, where
$N^A_\downarrow$ counts the down spins on the sublattice with $p_i=-1$. The
projected classical state therefore has the same magnitude on all these
configurations and carries only the Marshall sign.

\section{Methods}
\label{sec:methods}

\subsection{Fast updates and local energies}
\label{sec:updates}
Write $M_x=P_xF_x$ with the $2N_s\times N$ matrix $F_x=A\,D(x)\,A\,Q_0$ of
propagated orbitals. A hop replaces one row of $M_x$ and an exchange two.
Either move changes the fields on the set $C(x,y)$ of sites whose fields depend on
the occupation of a site of the move. With $A_C$ the columns of $A$ on the
spin orbitals of $C(x,y)$, $(AQ_0)_C$ the rows of $AQ_0$ on them, and $D_C$
the corresponding block of $D$,
\begin{equation}
 F_y=F_x+A_C\,\bigl[D_C(y)-D_C(x)\bigr]\,(AQ_0)_C .
\end{equation}
The matrix $M_y$ therefore differs from $M_x$ by a correction of rank at most
the number of replaced rows plus the number of changed fields, which is set
by the range and is independent of the lattice size. The ratio
$\det M_y/\det M_x$ follows from the matrix determinant lemma as a
determinant of that dimension, built from $M_x^{-1}$ and $F_xM_x^{-1}$, and
accepted moves update these matrices with the corresponding Woodbury
formula. When the rank exceeds $N$ the ratio is computed from a
factorization of $M_y$ itself. The local energy
$E_{\rm loc}(x)=\sum_yH_{xy}\Psi(y)/\Psi(x)$ requires these ratios for all
$y$ one hop away from $x$. For the paired mean-field states the same
construction applies after a particle-hole transformation of the down
spins.

\subsection{Logarithmic derivatives}
\label{sec:scores}
The optimization uses the logarithmic derivatives
$O_\theta(x)=\partial_\theta\ln\Psi(x)$ with respect to all parameters. With $L_x=P_xA$
and $R=AQ_0$, the determinant in Eq.~\eqref{eq:det} for an unpaired
mean-field state is $\det M_x=\det(L_xD(x)R)$, and its logarithmic derivative
with respect to one field is
\begin{equation}
 \frac{\partial\ln\Psi(x)}{\partial V_a(x)}
 =-D_{aa}(x)\bigl[R\,M_x^{-1}L_x\bigr]_{aa}\equiv-\nu_a(x),\qquad
 \nu_a(x)=\frac{\langle x|e^{-\tau K/2}\,\hat n_a\,e^{-\hat V[x]}\,
 e^{-\tau K/2}|\Phi_0\rangle}
 {\langle x|e^{-\tau K/2}\,e^{-\hat V[x]}\,e^{-\tau K/2}|\Phi_0\rangle}.
 \label{eq:midoccupation}
\end{equation}
Here $\nu_a(x)$ is the occupation of the spin orbital $a$ at the conditioned
gate, weighted by the amplitudes of the paths that end in $x$. Every
parameter $\theta$ of $\Gamma$ enters through the fields, so
\begin{equation}
 O_\theta(x)=-\sum_a\nu_a(x)\,\frac{\partial V_a(x)}{\partial\theta}.
\end{equation}
For the onsite and quadratic terms these derivatives are occupations, for
example $\partial V_{i\sigma}/\partial u=n^x_{i\bar\sigma}$, and for the
network they follow from Eq.~\eqref{eq:network} by the chain rule. The
propagation time enters through $\partial_\tau A=-\frac12TA$, which gives
\begin{equation}
 O_\tau(x)=-\tfrac12\operatorname{tr}\bigl[M_x^{-1}P_x
 \bigl(TADA+ADAT\bigr)Q_0\bigr].
\end{equation}
A parameter $\phi$ of the mean-field state changes $Q_0$, and
$O_\phi(x)=\operatorname{tr}[M_x^{-1}L_xD(x)A\,\partial_\phi Q_0]$, with
$\partial_\phi Q_0$ from first-order perturbation theory in the unoccupied
eigenvectors of the single-particle matrix of $H_{\rm MF}$.
The Jastrow derivatives are
$\frac12\sum_{r(ij)=r}\delta n_i\,\delta n_j$ and
$\frac12\sum_{r(ij)=r}s_is_j$.

\subsection{Sampling and initialization}
\label{sec:details}
Configurations at fixed $N_\uparrow$ and $N_\downarrow$ are sampled by the
Metropolis--Hastings algorithm with hops of single electrons to neighboring
sites and exchanges of opposite spins on neighboring sites, proposed
uniformly among the allowed moves. A sweep has one hop attempt per row of
$M_x$ and one exchange attempt per up electron, and consecutive samples are
separated by two sweeps. Energies and observables of the optimized states are
measured with fixed parameters from $4\times10^5$ samples.

States optimized from scratch start from $u=1$, $\tau t=0.4$,
and zero Jastrow coefficients.
The uniform unpaired states at half filling start from $h_{\rm AF}=0.5t$, and
the uniform paired states from $\Delta=0.5t$, $h_{\rm AF}=0.05t$, and, on
$8\times8$, $\mu=-0.5t$. The stripe
mean-field states start from bond-centered stripes with charge period 8, spin
period 16, and potential, staggered-field, and pairing amplitudes of $0.5t$. On the
$16\times4$ and $16\times6$ lattices the chemical potential of the paired
states is initialized by matching the mean-field filling to the target
filling.

\subsection{Optimization and protocols}
\label{sec:optimization}
All parameters, those of the mean-field state, $\tau$, $\Gamma$, and $J$, are
optimized together by stochastic reconfiguration~\cite{sorella1998,sorella2001}
of the energy per site. With the derivatives of Sec.~\ref{sec:scores}, the
covariance matrix and the forces are
$S_{ab}=\langle\Delta O_a\Delta O_b\rangle$ and
$f_a=\langle\Delta O_a\Delta e_{\rm loc}\rangle$, where $\Delta O=O-\langle
O\rangle$ and $e_{\rm loc}=E_{\rm loc}/N_s$ is the local energy per site. The
MARCH update~\cite{gu2025} solves
\begin{equation}
 (S+\lambda\Lambda_t)\,\delta\theta_t=-\Delta t\,f+\beta_1\lambda\Lambda_t\,\delta\theta_{t-1},
 \qquad
 \Lambda_t=\operatorname{diag}\bigl(\max(\sqrt{v_{t-1}},10^{-8})\bigr),\qquad
 v_{t}=\beta_2\,v_{t-1}+\bigl(\delta\theta_t-\delta\theta_{t-1}\bigr)^2 ,
 \label{eq:march}
\end{equation}
with $\beta_1=0.95$, $\beta_2=0.995$, and $\lambda=10^{-3}$, in parameter
space or in the equivalent sample-space form. The second moment starts at
$v=1$ or $v=10^{-4}$. Each update uses 4000 to 16384 samples, and the step
$\Delta t$ lies between 0.5 and 0.025, reduced in stages.

We optimize the network states in two ways. A direct optimization starts
from scratch, with the initial values of
Sec.~\ref{sec:details}, zero quadratic couplings, and random network
weights. The $W_{\mu k}$ and $b_\mu$ are Gaussian with standard deviations
$1/\sqrt d$ and 0.1, and the $v_\mu$ with $1/\sqrt h$. In a nested sequence
each state extends an optimized parent in range or in width. New input
weights and quadratic couplings start at zero, and new hidden units receive
random input weights and biases, drawn as above, and zero output weights, so
that the initial amplitudes equal those of the parent. The nested sequence of
the uniform paired states on $16\times4$ starts from the optimized $8\times8$
state with $N_c=2$ and $h=16$. Section~\ref{sec:histories} compares the
optimization histories of the two strategies.

\section{Additional results}
\label{sec:results}

\subsection{Energies}
\label{sec:energies}
Tables~\ref{tab:doped}--\ref{tab:stripes} list the energies per site of all
states together with reference values. None of the \PBF{} states is symmetry
projected.

\begin{table}[h]
\caption{Energy per site $E/t$ on the doped $8\times8$ lattice at $U/t=8$ and
$\delta=1/8$ with the uniform paired mean-field state, together with
reference values. Parentheses give the statistical error in the last digits.}
\label{tab:doped}
\begin{ruledtabular}
\begin{tabular}{lccccc}
 & $N_c=1$ & $N_c=2$ & $N_c=3$ & $N_c=5$ & $N_c=8$\\
\hline
onsite & \multicolumn{5}{c}{$-0.74409(6)$}\\
quadratic & & $-0.74588(6)$ & & & \\
$h=8$ & $-0.74840(5)$ & $-0.74860(5)$ & $-0.74891(5)$ & & \\
$h=16$ & $-0.74887(5)$ & $-0.74906(5)$ & $-0.74932(5)$ & $-0.74976(5)$ & $-0.74965(5)$\\
$h=32$ & $-0.74903(5)$ & $-0.74939(5)$ & $-0.74994(5)$ & $-0.75032(5)$ & $-0.75034(5)$\\
\hline
Jastrow-backflow VMC~\cite{wu2024,levy2024} & \multicolumn{5}{c}{$-0.74220(3)$}\\
HFDS, translation-projected~\cite{sharma2026} & \multicolumn{5}{c}{$-0.7454(9)$}\\
transformer~\cite{gu2025} & \multicolumn{5}{c}{$-0.7532$}\\
\end{tabular}
\end{ruledtabular}
\end{table}

\begin{table}[h]
\caption{Energy per site $E/t$ at half filling with the uniform unpaired
mean-field state and networks of width $h=16$, compared with exact
diagonalization on $4\times4$~\cite{anderson2012} and auxiliary-field QMC on
$8\times8$~\cite{qin2016}. Parentheses give the statistical error in the
last digits.}
\label{tab:half}
\begin{ruledtabular}
\begin{tabular}{lcccccc}
Lattice & $U/t$ & exact & onsite & $N_c=2$ & $N_c=3$ & $N_c=5$\\
\hline
$4\times4$ & 4 & $-0.851369$ & $-0.84655(4)$ & $-0.84880(4)$ & $-0.84903(4)$ & $-0.84940(4)$\\
 & 6 & $-0.659513$ & $-0.65353(5)$ & $-0.65836(3)$ & $-0.65851(4)$ & $-0.65850(3)$\\
 & 8 & $-0.529305$ & $-0.52352(6)$ & $-0.52862(3)$ & $-0.52876(3)$ & $-0.52876(3)$\\
$8\times8$ & 4 & $-0.86016(16)$ & $-0.857296(18)$ & $-0.858364(14)$ & $-0.858406(15)$ & $-0.858639(14)$\\
 & 6 & $-0.65875(31)$ & $-0.654469(25)$ & $-0.656572(13)$ & $-0.656782(14)$ & $-0.657132(14)$\\
 & 8 & $-0.52625(47)$ & $-0.521736(25)$ & $-0.524382(12)$ & $-0.524584(13)$ & $-0.524887(12)$\\
\end{tabular}
\end{ruledtabular}
\end{table}

\begin{table}[h]
\caption{Energy per site $E/t$ on the stripe lattices at $U/t=8$ and
$\delta=1/8$, together with reference values for each lattice. The reference
values are variational, without
symmetry projection unless stated, and those marked $^*$ include one Lanczos
step. Parentheses give the statistical error in the last digits.}
\label{tab:stripes}
\begin{ruledtabular}
\begin{tabular}{lllcccc}
Lattice & Mean-field state & $h$ & onsite & $N_c=2$ & $N_c=3$ & $N_c=5$\\
\hline
$16\times4$ & unpaired stripe & 16 & $-0.75649(5)$ & $-0.75879(4)$ & $-0.75897(4)$ & $-0.75911(4)$\\
 & & 32 & & $-0.75905(4)$ & $-0.75930(4)$ & $-0.75955(4)$\\
 & paired stripe & 16 & $-0.75432(5)$ & $-0.75699(4)$ & $-0.75744(4)$ & $-0.75768(4)$\\
 & & 32 & & $-0.75746(4)$ & $-0.75787(4)$ & $-0.75803(4)$\\
 & uniform paired & 16 & $-0.75422(5)$ & $-0.75714(5)$ & $-0.75775(5)$ & $-0.75796(4)$\\
 & & 32 & & $-0.75767(4)$ & $-0.75808(4)$ & $-0.75847(4)$\\
 & \multicolumn{2}{l}{HFDS~\cite{moreno2022}} & \multicolumn{4}{c}{$-0.753(2)$}\\
 & \multicolumn{2}{l}{hierarchical backflow, $K=2$~\cite{zhou2026}} & \multicolumn{4}{c}{$-0.7597$}\\
 & \multicolumn{2}{l}{tensor backflow, two forms~\cite{zhou2024}} & \multicolumn{4}{c}{$-0.7597^*$, $-0.7618^*$}\\
 & \multicolumn{2}{l}{residual hierarchical backflow~\cite{zhou2026}} & \multicolumn{4}{c}{$-0.7611$}\\
 & \multicolumn{2}{l}{transformer~\cite{gu2025}} & \multicolumn{4}{c}{$-0.76298$}\\
 & \multicolumn{2}{l}{convolutional backflow (ACE)~\cite{gu2026pareto}} & \multicolumn{4}{c}{$-0.76464(1)$}\\
 & \multicolumn{2}{l}{NN-fPEPS, symmetry-projected~\cite{chen2026stripes}} & \multicolumn{4}{c}{$-0.766455(14)$}\\
\hline
$16\times6$ & unpaired stripe & 16 & $-0.75118(4)$ & $-0.75328(4)$ & $-0.75354(3)$ & $-0.75378(3)$\\
 & & 32 & & $-0.75394(3)$ & $-0.75408(3)$ & $-0.75412(3)$\\
 & paired stripe & 16 & $-0.74869(4)$ & $-0.75176(3)$ & $-0.75215(3)$ & $-0.75229(4)$\\
 & & 32 & & $-0.75254(3)$ & $-0.75300(3)$ & $-0.75305(3)$\\
 & \multicolumn{2}{l}{Jastrow-backflow VMC, stripe~\cite{marino2022}} & \multicolumn{4}{c}{$-0.7486$}\\
\hline
$16\times16$ & unpaired stripe & 16 & $-0.75094(2)$ & $-0.75341(2)$ & $-0.75348(2)$ & \\
 & & 32 & & $-0.75373(2)$ & & \\
 & \multicolumn{2}{l}{Jastrow-backflow VMC, stripe~\cite{wu2024}} & \multicolumn{4}{c}{$-0.74885(2)$}\\
 & \multicolumn{2}{l}{tensor backflow~\cite{liang2025}} & \multicolumn{4}{c}{$-0.7509$, $-0.7552^*$}\\
 & \multicolumn{2}{l}{hierarchical backflow, $K=2$~\cite{zhou2026}} & \multicolumn{4}{c}{$-0.7526$}\\
 & \multicolumn{2}{l}{residual hierarchical backflow~\cite{zhou2026}} & \multicolumn{4}{c}{$-0.7543(2)$}\\
 & \multicolumn{2}{l}{transformer~\cite{gu2025}} & \multicolumn{4}{c}{$-0.7563$}\\
 & \multicolumn{2}{l}{VAFQMC, stripe~\cite{sorella2023,wu2024}} & \multicolumn{4}{c}{$-0.75865(3)$}\\
 & \multicolumn{2}{l}{NN-GPEPS, symmetry-projected~\cite{chi2026}} & \multicolumn{4}{c}{$-0.760115(11)$}\\
\end{tabular}
\end{ruledtabular}
\end{table}

\subsection{Optimization histories}
\label{sec:histories}
\begin{figure}[h]
\centering
\includegraphics{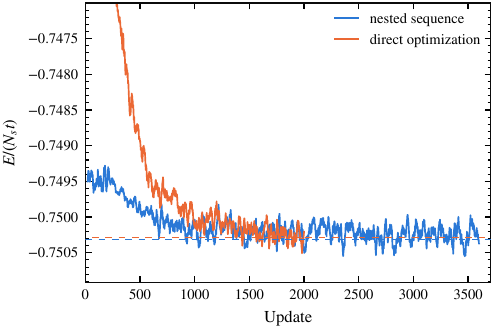}
\caption{Energy per site versus the number of updates for the state with $N_c=5$ and $h=32$
on the doped $8\times8$ lattice, optimized in a nested sequence and directly
from random network weights. The curves are averaged over 20 consecutive
updates. Dashed lines mark
the measured energies of the final states. The direct optimization starts at
$-0.719t$, above the range shown.}
\label{fig:histories}
\end{figure}

Figure~\ref{fig:histories} compares the two strategies for the state with
$N_c=5$ and $h=32$ on the doped $8\times8$ lattice. The nested sequence and
the direct optimization from random network weights reach the same energy
within errors.

\subsection{Number of variational parameters}
\label{sec:count}
Table~\ref{tab:count} lists the number of variational parameters of typical
\PBF{} states on each lattice. The network, with
the $h(d+2)$ parameters of Sec.~\ref{sec:gamma}, dominates the count, and its
size is set by $N_c$ and $h$. The counts of hierarchical and tensor backflow
grow as $N_eN_s$. For hierarchical backflow we evaluate the
count $zd_{\rm loc}^2KN_eN_s$ of Ref.~\cite{zhou2026}, with $z=5$ and
$d_{\rm loc}=4$. The tensor-backflow counts are those of nearest-neighbor
tensors in Ref.~\cite{liang2025}.

\begin{table}[h]
\caption{Number of variational parameters of typical \PBF{} states on each
lattice, and of hierarchical (HB, $K=2$) and tensor backflow on the same
lattices.}
\label{tab:count}
\begin{ruledtabular}
\begin{tabular}{llrrr}
Lattice & \PBF{} state & \PBF{} & HB, $K=2$ & tensor backflow\\
\hline
$8\times8$, $\delta=1/8$ & uniform paired, $N_c=5$, $h=32$ & 1706 & & \\
$16\times4$ & unpaired stripe, $N_c=5$, $h=32$ & 1432 & $5.7\times10^5$ & $2.9\times10^5$\\
$16\times4$ & paired stripe, $N_c=5$, $h=32$ & 1465 & & \\
$16\times6$ & unpaired stripe, $N_c=5$, $h=32$ & 1762 & & \\
$16\times6$ & paired stripe, $N_c=5$, $h=32$ & 1795 & & \\
$16\times16$ & unpaired stripe, $N_c=2$, $h=32$ & 758 & $9.2\times10^6$ & $4.6\times10^6$\\
$4\times4$, $\delta=0$ & uniform unpaired, $N_c=5$, $h=16$ & 566 & & \\
$8\times8$, $\delta=0$ & uniform unpaired, $N_c=5$, $h=16$ & 872 & & \\
\end{tabular}
\end{ruledtabular}
\end{table}

\subsection{Optimized parameters}
\label{sec:parameters}
With the onsite field the optimized $\tau t$ lies between 0.23 and 0.39 at
half filling and is 0.54 on the doped $8\times8$ lattice, so $\tau U$ lies
between 0.9 and 4.3. With the networks at $N_c=5$ and half filling, $\tau t$
lies between 0.30 and 0.61. The dressing time $1/|h_{\rm AF}|$ of the
classical N\'eel state in Sec.~\ref{sec:neel} is small compared with $\tau$
when $\tau|h_{\rm AF}|\gg1$. With the onsite field $\tau|h_{\rm AF}|$ stays below 0.7. With the networks at
$N_c=5$ it is 12, 22, and 18 on $4\times4$ at $U/t=4$, 6, and 8, and 0.5, 5,
and 12 on $8\times8$.

\subsection{Stripe structure}
\label{sec:structure}
The hole density of a column is $1-\langle n_i\rangle$ averaged over its
sites. The spin correlation is $C(c,i)=\langle\mathbf S_c\cdot\mathbf S_i\rangle$,
whose transverse part is evaluated with the local estimator of the spin
exchange. The reference site $c$ lies in the column with the largest staggered field
$|m_i|$ of the optimized mean-field state. Figure~5 of the main text shows
$C(c,i)$ on every site of the unpaired stripes.

\begin{figure}[h]
\centering
\includegraphics{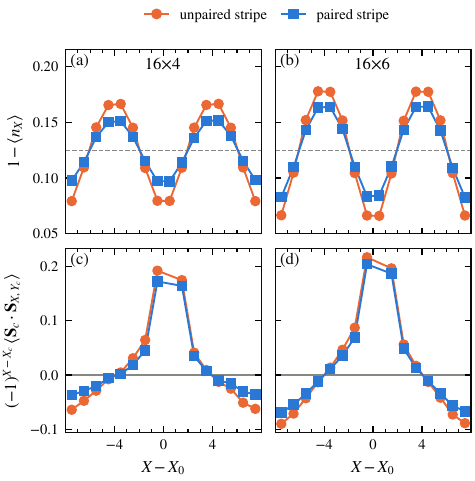}
\caption{Stripe structure of the $N_c=5$, $h=32$ states with unpaired and
paired stripe mean-field states on the $16\times4$ (left) and $16\times6$
(right) lattices. (a,b) Hole density averaged over each column. The dashed
line marks the mean hole density $\delta=1/8$. (c,d) Staggered spin correlation
$(-1)^{X-X_c}\langle\mathbf S_c\cdot\mathbf S_{X,Y_c}\rangle$ on the row
through $c$.}
\label{fig:profiles}
\end{figure}

Figure~\ref{fig:profiles} compares the unpaired and paired stripes through
the hole density of each column and the staggered correlation
$(-1)^{X-X_c}C(c,i)$ on the row through $c$. The column coordinate $X-X_0$ is
measured from the center $X_0$ of the antiferromagnetic domain that contains
$c$, the bond center next to $X_c$ whose two columns have the lower hole
density. It is oriented so that $c$ lies at $X-X_0=1/2$. For both mean-field
states the stripes are bond centered. The unpaired stripe has the larger
charge modulation and the stronger spin correlations.

\section{Configuration-conditioned fermionic Gaussian circuits}
\label{sec:circuits}
The propagator-backflow amplitude is the simplest member of the class
\begin{equation}
 \Psi(x)=J(x)\,\langle x|\,G_L[x]\cdots G_1[x]\,|\Phi_0\rangle,
 \label{eq:ccgc}
\end{equation}
in which every gate $G_\ell[x]=e^{-\hat q_\ell[x]}$ is generated by a
quadratic operator whose coefficients are read off from $x$. For fixed $x$
this is a noninteracting-fermion circuit. It maps Gaussian states onto
Gaussian states, and every amplitude is one determinant or Pfaffian. All
correlations beyond $J$ come from the $x$ dependence of the circuit. Any
determinant with configuration-dependent orbitals is formally one
configuration-dependent Gaussian transformation of a fixed Gaussian state.
Propagator backflow gives this transformation the structure of the
propagation, a short product of configuration-independent hopping gates and
local conditioned gates whose fields reduce to the Hartree field in the
simplest case.

Each part of the circuit can be extended within this class. By the
transformation of $c^\dagger_a$ in Sec.~\ref{sec:amplitude}, a gate conserving
the particle number maps the pair-product state
$\exp(\frac12\sum_{ab}F_{ab}c^\dagger_ac^\dagger_b)|0\rangle$ onto the
pair-product state with the pair function $e^{-q}Fe^{-q^{\mathsf T}}$. A
pair-product state with a free pair function~\cite{misawa2019} can therefore
replace $\Phi_0$. Each amplitude is then one Pfaffian, and the state allows
pairing together with transverse moments. A generator $\mathcal K$ with its
own variational hopping amplitudes can replace $K$, as in the one-body
propagators of variational auxiliary-field states~\cite{sorella2023,levy2024},
and the two hopping gates can use different generators. Every amplitude
remains one determinant.

Three further extensions stay within the class. Conditioned gates at several
imaginary times,
\begin{equation}
 \Psi(x)=J(x)\,\langle x|e^{-\tau_LK}e^{-\hat V_L[x]}\cdots
 e^{-\hat V_1[x]}e^{-\tau_0K}|\Phi_0\rangle ,
\end{equation}
extend the propagation to several conditioned layers. Conditioned hopping gates
act on bonds,
\begin{equation}
 B_{ij}[x]=\exp\Bigl[-t_{ij}(x)\sum_\sigma\bigl(c^\dagger_{i\sigma}
 c^{\phantom\dagger}_{j\sigma}+{\rm H.c.}\bigr)\Bigr],
\end{equation}
with $t_{ij}(x)$ a function of the occupations on and around the bond. The
onsite gate can also mix the spins,
$G_i[x]=\operatorname{diag}(e^{-V_{i\uparrow}},e^{-V_{i\downarrow}})
\,e^{-\kappa_i(x)(c^\dagger_{i\uparrow}c_{i\downarrow}+{\rm H.c.})}$, with
$\kappa_i(x)$ the output of a local network. The amplitude is still evaluated
on configurations of fixed $S^z$.